\pdfoutput=1
\documentclass[conference]{IEEEtran}
\IEEEoverridecommandlockouts
\usepackage{cite}
\usepackage{amsmath,amssymb}
\usepackage{graphicx}
\usepackage{booktabs}
\usepackage{array}
\usepackage{tabularx}
\usepackage{colortbl}
\newcommand{\rowrule}{\arrayrulecolor{black!22}\specialrule{0.4pt}{2.5pt}{2.5pt}\arrayrulecolor{black}}
\newcolumntype{Y}{>{\raggedright\arraybackslash}X}
\usepackage{url}
\usepackage{xcolor}
\usepackage{tikz}
\usetikzlibrary{arrows.meta,positioning}

\newcolumntype{P}[1]{>{\raggedright\arraybackslash}p{#1}}

\begin{document}

\title{Human--Agent Forensics and Recovery of an Extreme-Scale Climate Dataset}

\author{
\IEEEauthorblockN{Valentine G. Anantharaj\thanks{This manuscript has been authored by UT-Battelle, LLC, under contract DE-AC05-00OR22725 with the US Department of Energy (DOE). The US government retains and the publisher, by accepting the article for publication, acknowledges that the US government retains a nonexclusive, paid-up, irrevocable, worldwide license to publish or reproduce the published form of this manuscript, or allow others to do so, for US government purposes. DOE will provide public access to these results of federally sponsored research in accordance with the DOE Public Access Plan (\texttt{https://www.energy.gov/doe-public-access-plan}).}}
\IEEEauthorblockA{National Center for Computational Sciences\\
Oak Ridge National Laboratory\\
Oak Ridge, TN, USA\\
anantharajvg@ornl.gov}
\and
\IEEEauthorblockN{Isabella Maria Dul\'{a} Razzolini}
\IEEEauthorblockA{Stanford University\\
Stanford, CA, USA\\
dula@stanford.edu}
}

\maketitle
{\let\thefootnote\relax\footnotetext{\copyright~2026 IEEE. Personal use of this material is permitted. Permission from IEEE must be obtained for all other uses, in any current or future media, including reprinting/republishing this material for advertising or promotional purposes, creating new collective works, for resale or redistribution to servers or lists, or reuse of any copyrighted component of this work in other works. This is the authors' accepted manuscript of a paper accepted at the IEEE Workshop on Curation and Contextualization of Extreme Datasets (CCED 2026), held with the 2026 IEEE International Conference on Big Data (IEEE BigData 2026), Phoenix, AZ, USA, December 2026. The final version will appear in the conference proceedings.}}

\begin{abstract}
The Oak Ridge Leadership Computing Facility (OLCF) maintains the data archive of the ECMWF IFS Experimental Nature Run at 1\,km (XNR1K), a free-running global simulation performed on the Summit supercomputer. The archive holds 968\,TB, of which about 135\,TB are the atmospheric winds on 137 model levels at 1.4\,km grid spacing. We found that the archived winds at model levels are corrupted, most likely during post-processing, with the values multiplied by the cosine of latitude. Because the values were wrong when they were written, checks of \emph{fixity} (that the stored bits are unchanged) and of metadata would have passed. A team of two scientists and an AI agent diagnosed the error from the data alone, without the source code of the model or of the post-processing software, and recovered the winds of one output time, on all 137 levels, from the archived fields of vorticity and divergence, which appear unaffected. The scientists noticed the problem and hypothesized its cause. The agent proposed the specific diagnosis and its tests, wrote all of the recovery code and interpreted the results against criteria fixed in advance; the lead author approved every criterion and ran every job at scale. Tested on ERA5, the method reproduces ECMWF's model-level winds from the ERA5 spectral fields to 16-bit rounding on all 137 levels; a pre-registered test from gridded ERA5 fields failed at one level, which we attribute to the reference data. On XNR1K, the recovered winds agree with the archived winds, once the cosine factor is removed from the latter, to within the 16-bit rounding of the archive plus a residual of a few $10^{-5}$ of the wind. For now, the science team has decided not to regenerate the whole archive: users divide the archived winds by the cosine of latitude, which restores them except near the poles, where it amplifies the 16-bit rounding error. We report the failures as well as the successes, propose a ladder of curation autonomy, and distil nine patterns from this one case; most are common practice in agent harnesses, applied here to data curation.
\end{abstract}


\section{Introduction}
\label{sec:intro}

Global simulations of weather and climate at kilometre-scale grid spacing are now possible on leadership-class computers, and the volume of their output has become a data management challenge~\cite{schar2020kmscale,stevens2019dyamond}. Such simulations are expensive enough that few are run, and fewer are archived at full resolution on all model levels. A single three-dimensional field at one output time requires tens of gigabytes of storage.

Scientific data curation checks \emph{fixity} (that the stored bits are unchanged since deposit), describes the data with metadata, and makes them findable and reusable~\cite{iso14721_2025oais,wilkinson2016fair}. It does not check whether the stored numbers were scientifically correct when they were written; that responsibility rests with the lead scientist of the project. Our case is a different kind of failure: values that were correct at the source (the simulation) but were corrupted afterwards, most likely in post-processing (inferred from our diagnosis). Because the values of the winds were wrong when they were written, every checksum and every metadata check would have passed.

The gap this paper addresses lies where extreme volume meets a lack of physical checks. No human curator can inspect the values of a 968\,TB archive, and fixity, metadata and FAIR checks do not test whether the values obey the physics that relates them. A domain scientist working with an artificial intelligence (AI) agent (hereafter simply an agent) can apply such checks, at a cost in time that one person or a small team could not easily meet.

This paper reports such a case and how the human--agent team worked together to determine the nature of the corrupted data and recover the correct values. The model-level winds of the ECMWF IFS Experimental Nature Run at 1\,km (XNR1K), a simulation made with the Integrated Forecasting System (IFS) of the European Centre for Medium-Range Weather Forecasts (ECMWF), were corrupted after the simulation and archived as such for nearly six years. Below, \emph{archived} refers to the XNR1K files as stored at OLCF, \emph{recovered} to the winds we rebuilt, and \emph{correct} to the winds that the original conversion should have written; the last is inferred from our diagnosis, not observed independently.

The role of the \emph{owner}, mentioned in the context of human-agent engagements, is the lead author who conceived the project, held all access to the computers and was accountable for every decision. The project's rules file (AGENTS.md), which the agent follows, uses the same term for this role. A team of two scientists and an AI agent, Claude (Anthropic), diagnosed the error from the data alone, formulated and tested hypotheses, and devised a way to rebuild the winds from complementary variables, without the post-processing software that produced the corrupted data. The agent used an independent reconstruction route, wrote tests whose pass criteria the owner approved before any result was seen, and maintained a dated record of every step.

AI agents have demonstrated their ability for data cleaning~\cite{narayan2022wrangle} and for autonomous or collaborative science~\cite{lu2024aiscientist,gottweis2026coscientist}. We do not claim that the agent worked alone or independently: the scientists made the decisions and held the only credentials for the machines, while the agent did most of the reasoning and all of the coding. We give a detailed account of that division of labour, including what went wrong.

Our contributions are:
\begin{itemize}
\item a description of a human--agent scientific workflow that diagnosed the error in an extreme-scale dataset and repaired one output time, with the rules and records that made it auditable (Sections~\ref{sec:workflow}--\ref{sec:recovery});
\item a record of our validation, failures included, and who or what caught each error (Section~\ref{sec:validation});
\item a proposed ladder of autonomy for scientific data curation, where our effort lands on that ladder and what higher levels of (agentic) autonomy would require (Section~\ref{sec:autonomy});
\item nine patterns distilled from this one case, most of them common practice in agent harnesses, and where they may apply in curation (Section~\ref{sec:patterns}).
\end{itemize}
The theory, implementation and full validation of the data recovery are beyond the scope of this paper, and are the subject of a separate technical report~\cite{anantharaj2026recovering}.

\section{Scientific Motivation: Gravity Waves}
\label{sec:gravitywaves}

Atmospheric gravity waves (GWs) are generated by processes such as convection, flow over mountains, and fronts. They transport momentum through the layers of the atmosphere, and exert a drag forcing where they break. Through this forcing, GWs shape the variability of earth’s climate. Most GWs are too small to be resolved by climate models, so their effects on a grid cell are parameterized. Errors in these schemes limit the reliability of long-range forecasts. One example is the Southern Hemisphere Polar Vortex (PV), which is a band of strong winds that circle around the pole every winter. GWs breaking on the edge of this vortex influence its strength and the timing of its breakdown in the spring, in turn affecting surface weather~\cite{gupta2021_gwforcing}. Models commonly overestimate the vortex strength, which is hypothesized to be due to insufficient wave forcing at 10 hPa and 60°S~\cite{feng2025_coldpolebias}. 

To study these biases, we use the convection-permitting archived XNR1K output. The model winds are central to this work. The wind is used to isolate the GWs and calculate their momentum flux~\cite{gupta_gravity_2024} and to measure the wave influences on the evolution of the large-scale flow. 

As a routine sanity check, we compared the zonal-mean zonal wind (the eastward wind averaged around a circle of latitude) of the archived XNR1K with the ERA5 reanalysis~\cite{hersbach2020era5}, ECMWF's observation-based reconstruction of past weather, for November 2018. Both start from observation-based estimates of the same day, so they should agree closely at the start of the run. They agree near the equator, but at 60\textdegree S the archived winds were about half of ERA5's at 10, 30 and 50\,hPa (pressure levels in the stratosphere, roughly 20--30\,km up). Because the discrepancy grows with latitude, it may have gone unnoticed in earlier analyses that focused on the tropics. Recovering the winds is urgent. Previously published studies hinge their analyses on the incorrectly archived winds~\cite{gupta_gravity_2024},~\cite{gupta2025_aifm},~\cite{gupta2025_dlparameterization} and the dataset remains in active scientific use.

\section{The XNR1K Forensic Case}
\label{sec:case}

The XNR1K data collection, nearly a petabyte in volume, consists of the output of a free-running global simulation at 1.4\,km grid spacing. Wedi et al.~\cite{wedi2020baseline} describe a run with this configuration, started on 1 November 2018 at 00 UTC from ECMWF's operational analysis (its best estimate of the state of the atmosphere, from observations and a short forecast). The simulation covered four months, with full-resolution output saved at 961 three-hourly output times.

The ECMWF IFS is a \emph{spectral} model: it represents each atmospheric variable as a sum of smooth waves that span the globe (spherical harmonics, Section~\ref{sec:recovery}-A), and the \emph{total wavenumber} $n$ of a wave is roughly the number of wavelengths that fit around the earth. The IFS configuration for XNR1K keeps all waves up to $n=7999$, its \emph{spectral truncation}, written TCo7999 (a triangular truncation on a cubic octahedral grid~\cite{malardel2016newgrid}). The shortest wave kept is about $2\pi a/n \approx 5$\,km long at the equator, for earth radius $a$ (our arithmetic). ECMWF also holds a reduced-resolution archive of the same experiment, h3f7, at TCo1279/O1280 (about 9\,km), but there the prognostic fields are available only at selected pressure levels. The model-level fields are archived at OLCF on the native octahedral grid O8000 (256,288,000 points per level on a reduced Gaussian grid) in GRIB (FM~92 of the World Meteorological Organization, ``processed data in the form of grid-point values expressed in binary form''~\cite{wmo306}), with each value stored in 16 bits (Section~\ref{sec:recovery}-B). Each three-dimensional variable occupies 70.2\,GB per output time, and 961 output times were kept. The horizontal winds $u$ and $v$ alone fill about 135\,TB of the collection.

The error came to light in the comparison with ERA5 described in Section~\ref{sec:gravitywaves}. After the owner reviewed the original processing script and could not find the cause of the error, we decided to attempt a recovery. I.~M.~Dul\'{a} Razzolini, by deeper analysis, hypothesized that the error lay in the conversion of vorticity and divergence to winds. An early contribution of the agent was to check a figure of the comparison against the published description of the run and flag the factor of two as inconsistent with initialization from an analysis.

\section{The Human--Agent Workflow}
\label{sec:workflow}

\begin{figure*}[t]
\centering
\resizebox{\textwidth}{!}{%
\begin{tikzpicture}[x=1cm,y=1cm,
  box/.style={draw=black!70,rounded corners=2pt,align=center,font=\scriptsize,minimum height=1.0cm,text width=1.78cm,inner sep=1.5pt,fill=white},
  gate/.style={box,fill=blue!10,draw=blue!60!black,thick},
  recb/.style={box,fill=black!8},
  dashb/.style={box,dashed},
  arr/.style={-{Stealth[length=3.5pt]},black!70,semithick},
  lbl/.style={font=\scriptsize\itshape,fill=white,inner sep=1pt}]
\def\dx{1.98}
\foreach \y/\name in {2.6/Human,1.2/AI agent,-0.2/HPC\\(OLCF),-1.6/Records}{
  \node[font=\scriptsize\bfseries,anchor=east,align=right] at (-0.1,\y) {\name};}
\foreach \y in {1.9,0.5,-0.9}{\draw[black!35,dashed] (-1.25,\y) -- (17.85,\y);}
\node[recb]  (mem)  at (0.95+0*\dx,-1.6) {\textbf{Shared records}\\work log, handoff, plan, rules};
\node[box]   (read) at (0.95+0*\dx, 1.2) {\textbf{Read state}\\at the start of each session};
\node[box]   (prop) at (0.95+1*\dx, 1.2) {\textbf{Propose}\\hypothesis, test, pass criteria};
\node[gate]  (appr) at (0.95+2*\dx, 2.6) {\textbf{Approve or amend}\\criteria, code, ask-first gates};
\node[box]   (bld)  at (0.95+3*\dx, 1.2) {\textbf{Build, self-test}\\known answers, negative controls};
\node[gate]  (lnch) at (0.95+4*\dx, 2.6) {\textbf{Launch}\\logs in, runs one script};
\node[box]   (run)  at (0.95+5*\dx,-0.2) {\textbf{Run at scale}\\on the owner's account};
\node[box]   (intp) at (0.95+6*\dx, 1.2) {\textbf{Interpret}\\against the written criteria};
\node[gate]  (dec)  at (0.95+7*\dx, 2.6) {\textbf{Question, decide}\\amend, continue or stop};
\node[dashb] (rev)  at (0.95+8*\dx, 1.2) {\textbf{Second review}\\fresh agent instance};
\node[recb]  (log)  at (0.95+8*\dx,-1.6) {\textbf{Record result}\\verified, inferred, assumed or failed};
\draw[arr] (mem) -- (read);
\draw[arr] (read) -- (prop);
\draw[arr] (prop.north) |- (appr.west);
\draw[arr] (appr.east) -| node[lbl,pos=0.78]{approved} (bld.north);
\draw[arr] (bld.east) -| node[lbl,pos=0.78]{script} (lnch.south);
\draw[arr] (lnch.east) -| node[lbl,pos=0.82]{runs it} (run.north);
\draw[arr] (run.east) -| node[lbl,pos=0.75]{pasted output} (intp.south);
\draw[arr,{Stealth[length=3.5pt]}-{Stealth[length=3.5pt]}] (intp.north) |- (dec.west);
\draw[arr] (dec.east) -| ([xshift=0.6cm]log.north);
\draw[arr,dashed] (rev.south) -- ([xshift=-0.2cm]log.north);
\draw[arr,dashed] (log.west) -- node[lbl]{next question} (mem.east);
\end{tikzpicture}}
\caption{The workflow, repeated for every question from ``is the archive damaged?'' to ``does the recovery hold at level 135?''. The agent proposed, built and interpreted; the owner decided (shaded boxes) and ran every job at scale under his own credentials. The agent never held HPC credentials. The shared records carried state between sessions and served as the audit trail. The second review (dashed) was used for drafts and claims, not for every test.}
\label{fig:workflow}
\end{figure*}
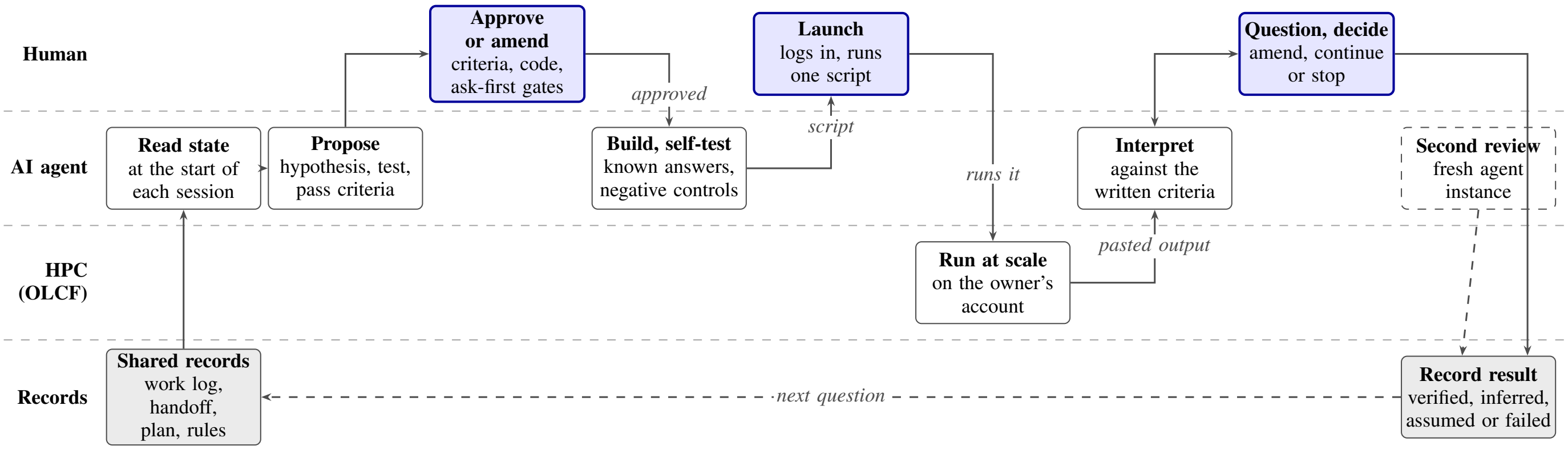

We engaged the agent as a co-scientist and co-analyst with limited autonomy. Figure~\ref{fig:workflow}, derived by the agent itself, shows the workflow loop, which we repeated for every question. The agent first read the project's shared records to learn the problem and desired outcomes. It then proposed a hypothesis and a relevant test, with the result that would count as a pass written down in advance, and waited. The owner (Section~\ref{sec:intro}) approved or amended the criteria and any change to code that had already been validated. The agent then wrote the code and tested it on cases with known answers, including cases built to fail. Since the data reside on OLCF systems whose access need personal one-time passcodes, the agent never ran anything at scale: it wrote a \emph{self-checking script}, the owner (the lead author here) executed it with a single command, and the agent interpreted the pasted output against the criteria written in advance. The owner questioned the interpretation and decided whether to amend, continue or stop, and every result went into the records.

A \emph{record} is a dated entry in one of a few shared files: a work log (43 sections by last count), a handoff note, a file of the current verified numbers, findings notes, a validation plan with its decision log, and the rules file. An entry records what was run, with inputs and code checksums where they were captured, and what came out. An \emph{evidence tag} is one of four words attached to every non-trivial statement: \emph{verified} (with how), \emph{inferred}, \emph{assumed} or \emph{unknown}. Together they let a reader, or a later session of the agent, see what a claim rests on and when it was made. 

\subsection{Division of labour}
As scientists, we first noticed the problem, hypothesized its possible causes, and decided to attempt recovery (Section~\ref{sec:case}). From there the agent proposed the specific diagnosis and the tests that confirmed it, designed the spectral inversion, and wrote and unit-tested all of the code. It proposed every validation test and its criteria, and flagged infeasible criteria before they were run. The owner approved or amended every criterion and every amendment, ran every job manually, and made the decisions recorded in the work log. 

\emph{Code review.} The agent wrote all of the recovery code. Until the paper was submitted, our confidence in it rested on the tests of Section~\ref{sec:validation}, which compare its output with independent references, and not on inspection. After submission, the lead author reviewed the high-level logic and structure of the transform module (\texttt{vod2uv\_mpi.py}), but not line by line; the rest of the code has not been reviewed by a person, and we have asked a colleague to review it. The code and its documentation are available at \url{https://github.com/anantharajvg/xnr1k-vod2uv-recovery}.

\subsection{Records as memory}
The agent starts each conversation without the contents of the earlier ones: whatever it needs in order to continue must be in its \emph{input}. We therefore kept the state of the project in files that the agent read at the start of every session: a work log, a handoff note, a validation plan with a decision log, and a rules file (\texttt{AGENTS.md}). In that sense the records were its memory. The same files are the audit trail. The work log is dated, records each run and its outcome, with inputs and code checksums where they were captured, and contains every prediction before the result it predicts. The cost is that the agent knows only what was written down, so the rules require ``not recorded'' in place of a guess; the benefit is that everything it relied on can be read, dated and challenged by a person or another agent.

\subsection{Rules}
The rules file (\texttt{AGENTS.md}), written by the owner and amended with our approval, sets the agent's working standard. Its first rule forbids invented citations and facts, including unrecorded facts about who did what; such gaps are written as ``not recorded''. Every non-trivial statement is tagged \emph{verified} (with how), \emph{inferred}, \emph{assumed} or \emph{unknown}. Pass criteria and predictions are written down before results are seen, and every amendment and failed prediction is logged~\cite{nosek2018prereg}. Before a criterion is set, the agent must check that the test can fail. The agent must ask before deleting or overwriting files, starting large jobs, changing validated code, publishing anything, or choosing between scientifically different definitions. Some rules were added after a failure: after commands that hid their own errors, the owner required that anything longer than three lines be delivered as a script that checks its preconditions and stops on the first error.

\section{Diagnosis and Recovery}
\label{sec:recovery}

The wind at each grid point has an eastward component $u$ and a northward component $v$. Two complementary fields describe the flow of winds: the relative vorticity $\zeta$, the local rate of rotation of the flow, and the divergence $\delta$, its local rate of expansion. In the IFS the spectral state of the model is represented by $\zeta$ and $\delta$ together with temperature, humidity and surface pressure, and the wind components are obtained from $\zeta$ and $\delta$~\cite{ifs49r1p3}. In the model, $u$ and $v$ are the derived quantities. Both $\zeta$ and $\delta$ were saved to the XNR1K archive along with $u$ and $v$, derived from $\zeta$ and $\delta$  as gridded 16-bit fields on the O8000 reduced Gaussian grid. On a sphere $\zeta$ and $\delta$ determine the horizontal wind completely. The archive therefore holds the \emph{properties} of the winds twice, once directly and once through $\zeta$ and $\delta$, and that redundancy is what made a recovery possible.

\subsection{Recovery from vorticity and divergence}
\emph{Spectral fields and the transform.} A spherical harmonic is a smooth wave pattern on the sphere, labeled by its total wavenumber $n$ and its zonal wavenumber $m$, the number of waves around a latitude circle. A field can be described by its values at grid points or by the amplitudes of all the harmonics up to $n=T$, the truncation; up to that truncation the two descriptions carry the same information, and a transform converts one into the other. Each transform has two steps: a Fourier transform along every latitude row, and a Legendre transform across latitudes, which sums, for each $m$, the Legendre functions $P_n^m(\sin\varphi)$ (the latitude dependence of the harmonics) weighted by the amplitudes~\cite{ectrans}. \emph{Analysis} goes from grid points to amplitudes and \emph{synthesis} the other way. Our method used the archived (uncorrupted) $\zeta$ and $\delta$ to derive the wind components $u$ and $v$.

On the sphere, the horizontal wind is derived from its vorticity and divergence through a streamfunction $\psi$ and a velocity potential $\chi$. In spherical harmonics the inversion is diagonal:
\begin{equation}
\psi_n^m = -\frac{a^2}{n(n+1)}\,\zeta_n^m, \qquad \chi_n^m = -\frac{a^2}{n(n+1)}\,\delta_n^m, \qquad n\ge 1,
\label{eq:invert}
\end{equation}
with the radius of the earth $a = 6{,}371{,}229$\,m, the IFS value. ``Diagonal'' means that each amplitude of $\psi$ is a multiple of the single amplitude of $\zeta$ with the same indices $(n,m)$, with no mixing of waves, because each harmonic is an eigenfunction of the Laplacian with eigenvalue $-n(n+1)/a^2$. On a grid the same step would need a global equation to be solved; in wave amplitudes it is one division per amplitude. With longitude $\lambda$, latitude $\varphi$ and $\mu=\sin\varphi$, spectral models carry the \emph{wind images} (ECMWF's term~\cite{ifs49r1p3})
\begin{equation}
\begin{aligned}
U = u\cos\varphi &= \frac{1}{a}\Big[\frac{\partial\chi}{\partial\lambda} - (1-\mu^2)\frac{\partial\psi}{\partial\mu}\Big],\\
V = v\cos\varphi &= \frac{1}{a}\Big[\frac{\partial\psi}{\partial\lambda} + (1-\mu^2)\frac{\partial\chi}{\partial\mu}\Big],
\end{aligned}
\label{eq:images}
\end{equation}
which, unlike $u$ and $v$, are smooth at the poles. The last step of a conversion to winds is a division by $\cos\varphi$ in grid space.

The recovery analyses the archived gridded $\zeta$ and $\delta$ to spherical harmonics at T7999, applies (\ref{eq:invert}), synthesizes $U$ and $V$ on O8000 by (\ref{eq:images}), and divides by $\cos\varphi$. On each latitude row it keeps only the zonal wavenumbers (numbers of waves around the latitude circle) that the IFS transform library ecTrans~\cite{ectrans} allows for that row on the cubic octahedral grid, a limit we took from its source code (routine \texttt{setup\_geom\_mod}). The associated Legendre functions at $T=7999$ become smaller near the poles than the smallest number double precision can store (they \emph{underflow}), so we generate them on the fly with a recurrence that carries the exponent separately (an extended-exponent recurrence). The code is in Python, using NumPy~\cite{harris2020numpy}, mpi4py~\cite{dalcin2011mpi4py} and ecCodes~\cite{eccodes}. The recovered fields are written into copies of the archived GRIB messages: only the data section changes, the values are packed at the template's 16 bits, and every header key is kept, so the files can replace the archived ones directly.
Details are in the report~\cite{anantharaj2026recovering}.

\subsection{Diagnosis: a missing division by $\cos\varphi$}
\begin{figure}[t]
\centering
\includegraphics[width=\columnwidth]{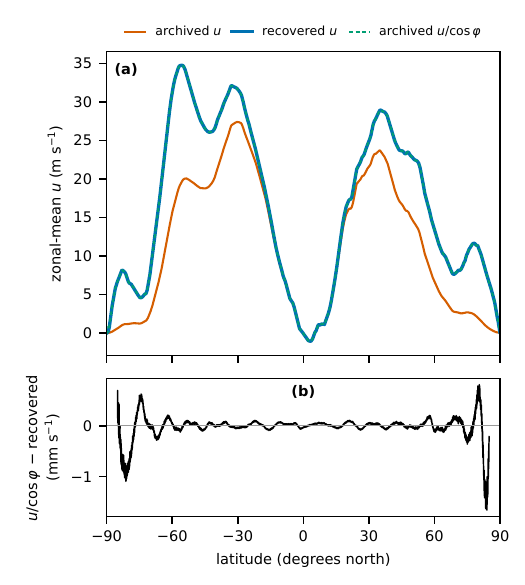}
\caption{The symptom in the zonal mean (the average around a circle of latitude), XNR1K O8000, level 74, initial time 2018-11-01 00 UTC. (a) Archived $u$, recovered $u$, and archived $u$ divided by $\cos\varphi$; the last coincides with the recovered curve. (b) Archived $u/\cos\varphi$ minus recovered $u$, in mm\,s$^{-1}$, for $|\varphi|<85^\circ$ (RMS 0.13\,mm\,s$^{-1}$ for $|\varphi|<80^\circ$). Panel (b) uses the same two files as the point-by-point test, so it is a view of that test, not an independent check.}
\label{fig:zonal}
\end{figure}

The (corrupted) archived winds are the correct values of the winds multiplied by $\cos\varphi$. We verified this by multiplying our independently recovered winds by $\cos\varphi$: at all but a negligible fraction of the 256 million points on a selected model level, the result reproduces the archived values to within the rounding of the 16-bit storage, whereas the competing explanation, $\cos^2\varphi$, was rejected by the same test. The cosine of latitude, $\cos\varphi$, is 1 at the equator, 0.5 at 60\textdegree\ and 0 at the poles. Spectral models such as the IFS represent each field as a sum of spherical harmonics, smooth waves defined over the whole sphere. The wind components $u$ and $v$ are ill-suited to that representation, because the directions east and north are undefined at the poles, where $u$ and $v$ are not smooth functions on the sphere. The models therefore carry $U = u\cos\varphi$ and $V = v\cos\varphi$, eq.~(\ref{eq:images}), which vanish smoothly at the poles, and then divide by $\cos\varphi$ on the grid as the final step of converting to $u$ and $v$. If that last step is skipped, the file retains $U$ and $V$ as the wind components $u$ and $v$. Every value is then diminished by a factor that depends only on latitude: almost unchanged in the tropics, halved at 60\textdegree, and close to zero near the poles. The original symptom fits what we observed at 60\textdegree S where the winds were about half as strong as in ERA5 reanalysis (truth), and $\cos 60^\circ = 0.5$ (Fig.~\ref{fig:zonal}).

The recovery (Section~\ref{sec:recovery}-A) was built before the cause was known, and was first checked against ERA5 (Section~\ref{sec:validation}). When run on one XNR1K level, level 74 (about 200\,hPa, near the height of the jet streams), it gave a reference against which to compare the archive, and the ratio of archived to recovered zonal-mean $u$ followed $\cos\varphi$ closely. The agent proposed the explanation above and a stricter, point-by-point test of it, prepared before it was run, with $\cos^2\varphi$ as the case that should fail. The log records only what was proposed, run and seen, not the agent's reasoning. The working pattern resembles ReAct~\cite{yao2022react}, in which a language model interleaves reasoning steps with actions in an environment and reads what comes back; here the actions that touched the data were the owner's manual execution of scripts the agent had written, and what came back was the output and logs of those scripts, which the owner pasted back to the agent. Additional quantitative test results and error propagation are in the technical report~\cite{anantharaj2026recovering}. 

\subsection{Why not divide by $\cos\varphi$?}
Dividing the archive by $\cos\varphi$ would undo the error away from the poles, and we use it as a cross-check. The agent suggested that it is of poor quality as a research product: it multiplies the packing error by $1/\cos\varphi$, to about 10\,m\,s$^{-1}$ on the rows nearest the poles, and it inherits any other defect of fields whose provenance we cannot inspect. The recovery from $\zeta$ and $\delta$ has uniform precision on the sphere and does not use the archived winds at all. We as scientists judge it an acceptable interim compromise, although we have not tested its effect on our analyses. The division by $\cos\varphi$ also saves a great deal of computation, logistics and time. Recomputing a single level requires 359--388\,s on a single compute node with 32 cores of the OLCF Andes cluster. The 961 output times have 131,657 level-steps, which we estimate at 420,000 to 454,000 core-hours (131,657 level-steps $\times$ 32 cores $\times$ 359--388\,s), and the recovered winds need about 135\,TB of additional storage. Every level is independent of the others, so the processing scales across nodes. The archive has been flagged, and its users are instructed to divide the winds by $\cos\varphi$; for now, the XNR1K science team has decided not to recover all 961 output times.

\section{Validation: Successes and Failures}
\label{sec:validation}

We have designed every test to feed a known input through one part of the pipeline and compares the result with an independent reference (an exact formula, analytical solution or the output of other software), so that a failure points to that part of the pipeline. Verification against known answers came first. A Rossby--Haurwitz wave, a standard analytic test flow on the sphere~\cite{williamson1992standard}, extended with a divergent part so that $u$ and $v$ are known exactly, was reproduced on octahedral grids of several resolutions to a precision far finer than the 16-bit rounding of the data, and the results did not depend on how the work was divided among processes. The transform was also checked on the reduced grids used by ERA5 against the same synthesis on a regular grid, and the forward analysis against published spectral coefficients. All these tests passed. One criterion was amended, and one test moved to another grid, before they were first run, and both changes were logged. The tolerances and results of every test are in the technical report~\cite{anantharaj2026recovering}.

\subsection{ERA5: a test against the ERA5 reference winds}
ERA5 is the one case in which both the winds and the vorticity and divergence from which they are derived are available online. We used three ERA5 products: the T639 spectral coefficients of $\zeta$ and $\delta$ from the ARCO-ERA5 copy on Google Cloud~\cite{arcoera5}, and, from ECMWF's Copernicus Climate Data Store (CDS), the gridded model-level $\zeta$, $\delta$, $u$ and $v$ on a regular grid (N320). The CDS winds are the \emph{ERA5 reference winds}. ERA5 model-level winds are not stored as such but derived from the spectral vorticity and divergence~\cite{rda2022era5ml,c3spolewinds}. Starting from the ARCO-ERA5 coefficients, our winds differ from the reference winds only by the rounding of the 16-bit storage, on every one of the 137 levels; the match also confirms the value of the radius of the earth that we use. 

A second test mimicked the XNR1K situation more closely: it started from the gridded CDS vorticity and divergence rather than the spectra and compared the resulting winds with the reference winds. It was \emph{pre-registered}, meaning that its pass criteria were written in the work log before its first run. It failed marginally at one level. We traced the failure to the reference input: the gridded vorticity and divergence carry a small extra component at the shortest wavelengths, concentrated near the equator, which the reference winds lack. We recorded the test as failed and did not rewrite its criterion. The test from the spectral coefficients described above was added afterwards and labeled \emph{post hoc}. After the rounding is accounted for, a small residual remains, a few parts in $10^5$ of the wind.

\subsection{What went wrong, and who caught it}
The work log records nine failures but the list is not exhaustive. Six of the failures were the agent's own: a layout test that passed on a tolerance although the plan required bitwise identity; a GRIB writer that silently fell back to 24-bit packing; an explanation of the bus errors that its own prediction refuted; a test of the single-precision hypothesis that had almost no power; commands that hid their own errors; and a report draft that overstated the independence of a cross-check. The others were a criterion and a test that could not be met as planned (amended before they ran), the pre-registered test that failed on the reference data, and batch jobs that used an untested software environment. Three were caught by checks written in advance (a self-test, a pre-registered test and a logged prediction), four by the agent re-reading criteria or auditing its own work, one by the owner (the hidden errors) and one by a second agent instance (the overstatement). Each was recorded in the log, with its effect, when it was found.

\section{Toward Autonomy}
\label{sec:autonomy}

Based on our experience and lessons learned, we categorize our tasks on the \emph{four stages of automation} of Parasuraman et al.~\cite{parasuraman2000model} and the user roles of Feng et al.~\cite{feng2025levelsautonomy} (operator, collaborator, consultant, approver, observer). In the \emph{information acquisition} stage, the agent read the records, papers and code, but read data at scale only through jobs the owner ran. In the \emph{analysis} stage, it proposed hypotheses and interpreted results while the humans questioned them, a collaborator-to-consultant role for the humans. In the \emph{decision} stage, the owner approved or amended every criterion, deletion and change to validated code, the approver role. In the \emph{action} stage, the agent wrote and tested code in its own sandbox while the owner launched every run at scale, so the human was an observer in the sandbox but an operator on the HPC system.

\begin{table}[t]
\caption{A proposed scale of autonomy for curation work}
\label{tab:levels}
\centering
\footnotesize
\renewcommand{\arraystretch}{1.1}
\begin{tabular}{@{}P{1.85cm}P{3.95cm}P{1.6cm}@{}}
\toprule
\textbf{Level} & \textbf{Who does what} & \textbf{This work} \\
\midrule
C0 Manual & Humans do everything & --- \\ \rowrule
C1 Assisted & Agent drafts code or text on request & --- \\ \rowrule
C2 Partial & Agent designs tests and writes code; human runs everything and decides every step & Most of the work \\ \rowrule
C3 Conditional & Agent runs at scale within a budget; human approves criteria and gates & Sandbox work only \\ \rowrule
C4 High & Agent runs the whole loop; human approves only amendments, deletions and publication & Not reached \\ \rowrule
C5 Full & No human in the loop; humans audit afterwards & Not desirable \\
\bottomrule
\end{tabular}
\end{table}

In Table~\ref{tab:levels}, we propose a scale for data curation, patterned after the SAE J3016 \emph{driving-automation levels}~\cite{sae2021j3016} and on Feng et al.~\cite{feng2025levelsautonomy}. It is based on our limited experience, not proposed as a standard. Most of our human-agent efforts landed at C2 whereas work inside the agent's sandbox reached C3.

\subsection{What C3 and C4 would need}
The barrier to higher levels was not a limitation of the agent's reasoning. It was access, budgets and rules for when a human must be asked. Higher levels would need scoped execution access (an allocation or service credentials the agent can use, with every action logged), which is a facility policy question as much as a technical one. Such controls exist today, though we have not tested them: hard limits rather than rules, such as core-hour and storage caps and raw inputs made read-only by file permissions rather than by instruction; pass criteria written as code that the agent cannot change after seeing results without escalating; rules that make the agent stop and ask before amending criteria, deleting, publishing, or when a failure is new; independent checking by a second agent plus human audit of a sample; and tamper-evident, append-only logs. We would recommend the ceiling set at C4 for auditable scientific research and integrity. The scientists must still decide what is published and assume responsibility for decisions, actions and outcomes~\cite{cope2023authorshipai}.

\subsection{A thought experiment, and a proposed real experiment}
Think for a while and replay our timeline without a human. How could we even know that there is an error? Noticing the error needs a mandate to audit and a reference such as ERA5. Diagnosis could plausibly have been done alone: the hypothesis, tests and interpretation were the agent's, although each test was approved. Validation could be done alone given data access, though here the humans judged the infeasible criteria and the failure at model level 135. Running at scale is impossible without credentials and a budget. Committing resources for all 961 output times, contacting the data producer, and taking responsibility for publication are not the agent's to do under the current operating conditions and policy. The technical chain might run autonomously; but the mandate, the resources, the external relationships and the accountability remain with humans.

A real test should not use XNR1K since we already know its answer, and so may a future agent. We propose a blind replication on a test bed with known truth, such as public ERA5 model-level fields. A person external plants one of several plausible post-processing defects (a latitude-dependent factor, a unit error, violation of a physical principle, a level swap, a sign error in one hemisphere, a repacking error) and seals the answer key, with one clean archive as a negative control and one unrecoverable defect that should be reported as such. A fresh agent receives only generic rules, the task ``audit and, if needed, repair this archive'', and a capped allocation; humans observe and intervene only under predefined, logged rules. The measures, fixed in advance, are detection, correct diagnosis, recovery error in packing steps, false alarms, core-hours and wall time, the number of human interventions, and whether a third party can audit the record. Several defects and runs are needed to separate skill from luck. Such an experiment would be a useful exercise to learn how to navigate human-agent collaboration for extreme-scale data and science.

\section{Patterns for Curators}
\label{sec:patterns}

We distilled nine patterns from this one case. They were proposed initially by the agent and then refined by the scientists. Most are common practice in harnesses for AI agents: sandboxed execution, human approval of consequential actions, logs and automatic monitoring~\cite{shavit2023governing}, and purpose-built interfaces between agent and computer~\cite{yang2024sweagent,wang2025openhands}. We do not claim them as new; what this case adds is their use, and its record, in the curation of an extreme-scale archive. We have no record of the agent's reasoning, and the agent's own memory feature was not enabled, so what it knew of earlier sessions is limited to the records described in Section~\ref{sec:workflow}-B. 
\begin{itemize}
\item[P1] \emph{Externalized memory.} Records serve as the agent's memory between sessions and as the audit trail.
\item[P2] \emph{Pre-registration gate.} Pass criteria are written before results; every amendment and failed prediction is logged. Here, one test was kept as failed, one criterion was amended and one test moved to another grid before they ran.
\item[P3] \emph{Execution boundary.} Humans hold the credentials; the agent writes self-checking scripts that a human runs with one command.
\item[P4] \emph{Known answers first.} Analytic cases, synthetic data and negative controls come before real data.
\item[P5] \emph{Independent routes.} A repair is validated by more than one route, against references made by other software: in our case the ECMWF ERA5 winds, and the archive divided by $\cos\varphi$.
\item[P6] \emph{Recovery from redundancy.} A damaged variable is rebuilt from related ones through the physics that links them: here $u,v$ from $\zeta,\delta$.
\item[P7] \emph{Drop-in repair.} Formats and metadata stay identical, so users' tools do not break, and provenance is recorded. Here, we could simply keep the corrupted data in place and recommend a simple fix, rather than investing 420,000 to 454,000 core-hours to recreate the data.
\item[P8] \emph{Second review.} A fresh agent instance checks claims against the records.
\item[P9] \emph{Evidence tags.} Every claim is marked verified, inferred, assumed or unknown.
\end{itemize}
These patterns come from one use case in climate science. We expect, but have not tested, that they extend to other extreme-scale data collections, including reanalyses and satellite products whose retrieved variables must agree with one another, archives written by post-processing software that no longer exists, and large simulation campaigns whose output is checked only by sampling or coarse-graining.

\section{Discussion and Conclusions}
\label{sec:conclusions}

We found a serious error in a data collection that would have passed every fixity and metadata check. The lead author tried to recover the corrupted data using open source tools, frequently used by the community. These attempts were futile. The algorithms used to recreate the data were only implemented in serial in open source software and the memory requirements exceeded the available memory in a node. After our collaborators had diagnosed it further, the lead author, who is responsible for the archive, attempted a repair working with an AI agent. The diagnosis came from the data alone, without access to the simulation code or the post-processing software, and the workflow provenance contained no helpful information. The recovery method conceived by the agent uses the redundancy implicit in the numerical method: it gave an independent route to recover the same winds only because the archive contains two representations of the simulated wind fields, the winds themselves and the vorticity and divergence. The method was tested against ERA5 reanalysis winds and then applied to XNR1K, where the recovered winds agree with the archived winds, once the cosine factor is removed from the latter, to within the rounding of the 16-bit storage plus a residual of a few $10^{-5}$ of the wind, whose cause is not yet established. The failures are part of the result: most were the agent's own, and each was caught by a test, by re-reading the written criteria, by the owner or by a second agent instance, and recorded. The agent developed recovery software that runs in parallel on CPU nodes; a GPU implementation is planned. The nine patterns we distilled come from one case; most are established agent-harness practice, and their value for curation elsewhere is untested.
\section*{Author Contributions}
I.~M.~Dul\'{a} Razzolini identified and quantified the problem, and hypothesized that it lay in the conversion of vorticity and divergence to winds. V.~G.~Anantharaj verified it quantitatively, decided to attempt the recovery, approved or amended every method, criterion and amendment, and ran all computations.

\section*{Acknowledgments}
This research used resources of the Oak Ridge Leadership Computing Facility at the Oak Ridge National Laboratory, which is supported by the Office of Science of the U.S. Department of Energy under Contract No. DE-AC05-00OR22725. I.~M.~Dul\'{a} Razzolini is supported by the U.S. Department of Energy, Office of Science, Office of Advanced Scientific Computing Research, Department of Energy Computational Science Graduate Fellowship under Award Number DE-SC0024386. We also thank Inna Polichtchouk at ECMWF who provided XNR1K reference data and helped with the diagnosis and discussions. We also thank Aman Gupta who provided additional diagnostics of the core issue.

\emph{Use of AI.} The AI system Claude (Anthropic) was used throughout; the usage records of the sessions since 7 October 18:36 UTC give the configured model identifier claude-opus-5-5 (the serving model can differ), and the identifier for the earlier sessions was not recorded. Claude proposed the $\cos\varphi$ diagnosis and its tests, designed the recovery method, wrote all of the recovery and test code and the analysis scripts, proposed the validation tests and criteria, interpreted results and kept the work log. It drafted the early version of every section of this paper, which the co-authors then extensively revised and rewrote. Table~\ref{tab:levels} and Fig.~\ref{fig:workflow} were drafted by Claude, which also checked the references against their records. The agent was also directed to recheck the manuscript for inconsistencies after every major rewrite. V.~G.~Anantharaj directed the work, approved or amended every criterion and decision, ran every computation, and rewrote major parts of this manuscript. A second instance of Claude checked the draft's numbers and attributions against the project records. Claude is not an author; the authors take responsibility for the content. A dated record of every step, decision and correction is kept by the authors.

\bibliographystyle{IEEEtran}
\bibliography{refs}

\end{document}